\pdfoutput=1 
\documentclass[9pt,twocolumn]{extarticle}

\usepackage[a4paper,top=19mm,bottom=20mm,left=15mm,right=15mm,columnsep=6mm]{geometry}
\usepackage[T1]{fontenc}
\usepackage{newtxtext,newtxmath}
\usepackage[scaled=0.9]{helvet}
\usepackage[final]{microtype}
\usepackage{graphicx}
\usepackage{booktabs,tabularx,multirow}
\usepackage[table]{xcolor}
\usepackage{tikz}
\usetikzlibrary{arrows.meta,positioning,fit,backgrounds,calc,shapes.geometric}
\usepackage[labelfont={bf,sf},textfont=sf,font=footnotesize,labelsep=period,justification=justified,singlelinecheck=false]{caption}
\usepackage[super,sort&compress,comma]{natbib}
\usepackage{titlesec}
\usepackage{enumitem}
\usepackage{fancyhdr}
\usepackage{lastpage}
\usepackage{xurl}
\usepackage{xspace}
\usepackage[colorlinks=true,linkcolor=natblue,citecolor=natblue,urlcolor=natblue,pdfusetitle]{hyperref}

\usepackage{orcidlink}

\definecolor{natblue}{HTML}{1F4E8C}
\definecolor{pqblue}{HTML}{2B6CB0}
\definecolor{pqlight}{HTML}{E6EEF8}
\definecolor{hybrid}{HTML}{7B4FB5}
\definecolor{classic}{HTML}{9AA5B1}
\definecolor{symgreen}{HTML}{2F855A}
\definecolor{symlight}{HTML}{E6F4EC}
\definecolor{warnred}{HTML}{B83232}
\definecolor{rule}{HTML}{CBD5E0}

\hypersetup{pdftitle={Post-quantum migration of a deployed quantum-computing web platform},
  pdfauthor={Hussain Billah, Murad Hossain Sarker, Nasrullah Masud, Mahmudul Hasan},
  pdfkeywords={post-quantum cryptography, ML-KEM, ML-DSA, FIPS 203, FIPS 204, TLS 1.3, SSH, migration, attestation}}

\titleformat{\section}{\normalfont\sffamily\bfseries\large}{}{0pt}{}
\titlespacing*{\section}{0pt}{9pt plus 2pt}{3pt}
\titleformat{\subsection}{\normalfont\sffamily\bfseries\small}{}{0pt}{}
\titlespacing*{\subsection}{0pt}{7pt plus 2pt}{2pt}
\titleformat{\paragraph}[runin]{\normalfont\sffamily\bfseries\small}{}{0pt}{}[.]
\titlespacing*{\paragraph}{0pt}{4pt}{0.6em}

\setlist{nosep,leftmargin=1.2em}

\fancypagestyle{first}{\fancyhf{}\fancyfoot[C]{\sffamily\scriptsize Preprint, 24 December 2026. Not peer reviewed.}}

\newcolumntype{L}[1]{>{\raggedright\arraybackslash}p{#1}}
\newcommand{\code}[1]{\texttt{#1}}
\newcommand{\ms}{\,ms\xspace}
\newcommand{\B}{\,B\xspace}

\makeatletter
\renewcommand\@biblabel[1]{#1.}
\makeatother

\begin{document}

\twocolumn[{%
\thispagestyle{first}
\begin{flushleft}
{\sffamily\small\color{natblue}\textbf{Preprint}\quad|\quad Cryptography and security}\par\vspace{5pt}
{\sffamily\bfseries\fontsize{19}{22}\selectfont Post-quantum migration of a deployed quantum-computing web platform: key-storage repair, ML-DSA attestation and remote readiness measurement\par}
\vspace{8pt}
{\sffamily\normalsize Hussain Billah\,\orcidlink{0009-0009-5686-619X}\textsuperscript{1,*}, Murad Hossain Sarker\textsuperscript{1}, Nasrullah Masud\textsuperscript{1} \& Mahmudul Hasan\textsuperscript{1}}\par
\vspace{3pt}
{\sffamily\footnotesize \textsuperscript{1}Sonicium Quantum Lab Ltd., 5th Floor, Opolok, 225 Senpara Parbata Lane, Mirpur-10, Dhaka-1216, Bangladesh.\\ \textsuperscript{*}Corresponding author. ORCID: H.B., \href{https://orcid.org/0009-0009-5686-619X}{0009-0009-5686-619X}.}\par
\vspace{8pt}
\end{flushleft}
\noindent\colorbox{pqlight}{\parbox{\dimexpr\textwidth-2\fboxsep\relax}{\vspace{4pt}\sffamily\bfseries\small
Data encrypted today can be recorded and decrypted once a large quantum computer exists, and the standards that answer this threat---ML-KEM (FIPS~203) and ML-DSA (FIPS~204)---were published in 2024. Here we give a reproducible account of a partial, measured migration of a small platform that runs on managed cloud services and uses IBM Quantum hardware. An audit first found two serious flaws: stored API keys were encrypted under a key derivable from a public JSON Web Token header, and result certificates could be forged by anyone. We replaced the first with AES-256-GCM under a vault-held master key and per-user HKDF subkeys, and the second with ML-DSA-65 attestations over facts the server reads itself, checkable by any FIPS~204 implementation. That path has been exercised with synthetic records through the production code; no signed proof has yet been observed from a live hardware job, and a valid signature attests what the server recorded, not the correctness of the computation. We also measure readiness remotely, keeping apart what a server supports and what a connection uses: one-message probes offering only the ML-KEM hybrids found all six endpoints the platform depends on selecting X25519MLKEM768 (18 of 18, three per endpoint), and 11 of 12 completed, authenticated TLS~1.3 handshakes used it, one token service excepted. A third-party scan of the website by Qualys SSL Labs reported the same group on all four of its addresses. The platform's own outbound connections are the gap: the open-source build of its edge runtime negotiated only X25519. Against servers we configured ourselves the probe's positive verdicts held, while its negative one conflated a server offering no hybrid with one that declined TLS~1.3. Public-key authentication remains classical throughout. Verifying an attestation in pure JavaScript took a median of 2.5--5.4\ms in three runs on one laptop, 1.1--1.6 times Ed25519; signing took 8--13 times as long, once per result. Code and data are released with the paper.
\vspace{4pt}}}
\vspace{12pt}
}]

\section{Introduction}

A quantum computer large enough to run Shor's algorithm\cite{shor1997} would break RSA and elliptic-curve cryptography, the public-key systems that protect almost all Internet traffic\cite{bernstein2017}. Estimates of the resources needed have fallen steadily: in 2021 factoring a 2048-bit RSA modulus was estimated to need 20 million noisy qubits for eight hours\cite{gidney2021}, and a 2025 analysis brought this below one million\cite{gidney2025}. Whatever the date such a machine appears, data encrypted with today's key exchanges is already exposed: ciphertext recorded now can be decrypted later (``harvest now, decrypt later'')\cite{mosca2018}. Signatures differ. Forging one requires the quantum computer at the moment of the attack, so authentication is a later deadline than confidentiality.

The standards that answer the threat now exist. NIST published ML-KEM, a lattice-based key-encapsulation mechanism, as FIPS~203 and ML-DSA, a lattice-based signature scheme, as FIPS~204 in 2024\cite{fips203,fips204}, derived from CRYSTALS-Kyber and CRYSTALS-Dilithium\cite{bos2018,ducas2018}. NIST's final transition report deprecates quantum-vulnerable public-key algorithms after 2030 and disallows them under NIST standards after 2035\cite{nistir8547}. Under Executive Order 14412, federal high-value assets and high-impact systems must use post-quantum key establishment by 31 December 2030 and post-quantum signatures by 31 December 2031 (refs.~\citenum{nistir8547,eo14412}). Deployment has followed in the protocols that matter most for confidentiality. The hybrid TLS~1.3 group X25519MLKEM768, which combines X25519 with ML-KEM-768, was standardised in 2026 (refs.~\citenum{rfc9954,rfc10024}) and is offered by mainstream browsers and content-delivery networks. In SSH, the ML-KEM and sntrup761 hybrids are specified in RFC~10042 and RFC~9941 (refs.~\citenum{rfc10042,rfc9941}). OpenSSH made \code{mlkem768x25519-sha256} its default key exchange in version~10.0 and, from version~10.1, warns on every connection that does not use a post-quantum key exchange\cite{openssh10,openssh101}. Version~10.6 also logs such connections on the server and adds a hybrid ML-DSA-44 and Ed25519 signature algorithm\cite{openssh106}.

Most published migration guidance is written for large organisations with their own infrastructure and cryptography teams, and Internet-scale measurements already show that post-quantum TLS support is concentrated in a few content-delivery networks\cite{wickramasinghe2026,dubey2026,haque2026,loizou2026}. This paper documents the view from the other end: Sonicium Quantum Lab (SQLL), a small platform that offers quantum-computing tools over the web, runs on managed services (a content-delivery network, a hosted Postgres database with serverless edge functions, a hosted application server, an e-mail API) and sends jobs to IBM Quantum processors. Much of its transport security is chosen by these vendors, not by the platform. Its own cryptography lives in a handful of places: stored credentials for third-party services, certificates that vouch for results computed on quantum hardware, and a web scanner that reports on other sites' security.

The scope needs stating at the outset, because ``post-quantum migration'' is easily read as a finished state. Ours is partial and measured, and we use the term in that sense throughout. Where the platform holds its own keys or issues its own statements---stored credentials and certificates for results---it now uses post-quantum or symmetric cryptography, and we report what that cost. Where transport security is chosen by a vendor, we measured which key exchange is offered and which one a connection actually uses, rather than changing it. Public-key authentication is untouched, because no browser accepts a post-quantum certificate yet: certificates are ECDSA and RSA. The database provider's session tokens are a separate case, signed with HMAC, which is symmetric and not broken by Shor's algorithm. The platform is therefore not end-to-end quantum-safe, and Table~\ref{tab:inventory} is deliberately a mixed picture. Which components remain classical, and why, is one of the results rather than an omission.

One question organises what follows: for each security claim a managed platform makes to its users, who controls the mechanism behind it, and what evidence can the operator obtain that it worked? The key-storage repair, the signed results and the transport measurements each answer a different part of it, and Table~\ref{tab:inventory} answers it row by row, including the rows where the answer is that we do not know.

We make four contributions. First, an inventory of the platform's cryptographic assets before and after the migration (Table~\ref{tab:inventory}). Second, two vulnerabilities found by the audit that preceded the migration---a storage key derivable from public data and forgeable result certificates---together with their fixes and how the fixes were verified. Third, a scheme that signs records of quantum-hardware results with ML-DSA-65, so that anyone can check independently what the server recorded; we report its implementation and its tests, not a live hardware demonstration. Fourth, remote probes that read a server's TLS key exchange, certificate keys and SSH key exchange from one opening message each, validated against OpenSSL and OpenSSH. Measuring post-quantum TLS is not new in itself\cite{wickramasinghe2026,dubey2026,haque2026,loizou2026}; what we add is the operator's view of one small platform: which links it controls, which it inherits from vendors, and how each can be checked. We report measured costs for every post-quantum operation the platform performs, in two runtimes, and the results of probing every service it depends on.

\section{System and threat model}

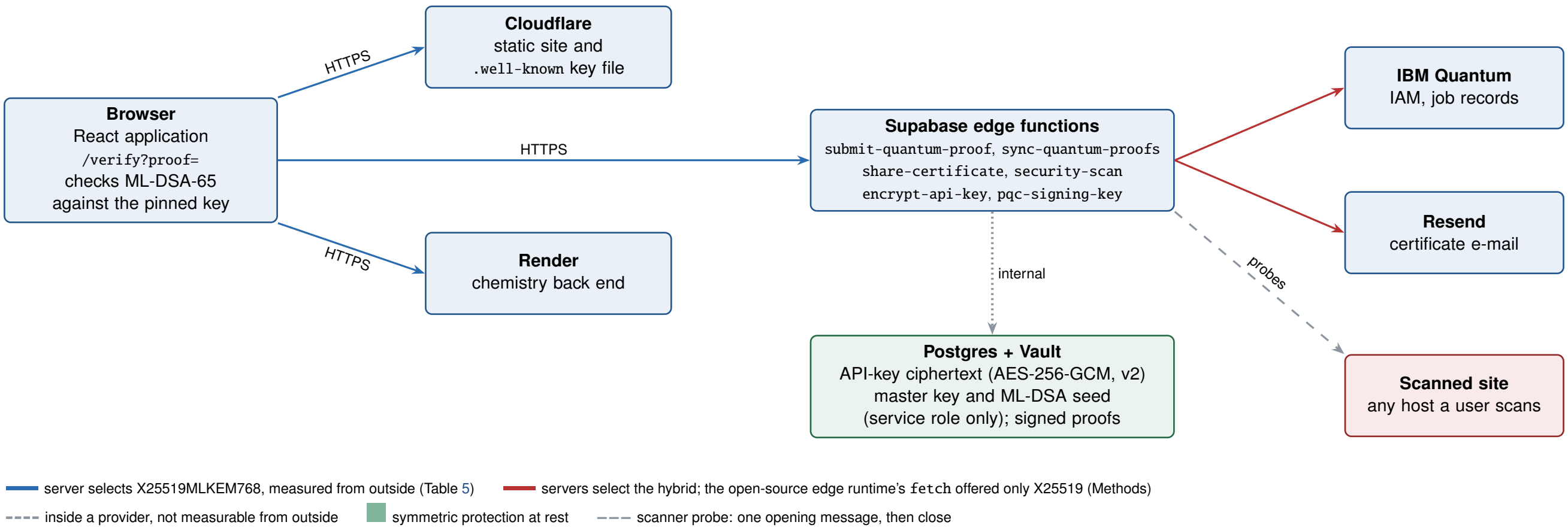
\begin{figure*}[t]
\centering
\begin{tikzpicture}[
  font=\sffamily\scriptsize,
  box/.style={draw=#1!80!black,fill=#1!10,rounded corners=2pt,align=center,minimum height=9mm,inner sep=3pt,line width=0.5pt},
  box/.default=classic,
  lab/.style={font=\sffamily\tiny,align=center,inner sep=1.5pt},
  arr/.style={-{Stealth[length=4pt]},line width=0.6pt},
  pq/.style={arr,draw=pqblue},
  cl/.style={arr,draw=classic!90!black,dashed},
  un/.style={arr,draw=classic!90!black,densely dotted,line width=0.8pt},
  ob/.style={arr,draw=warnred}]
  \node[box=pqblue,text width=28mm] (browser) at (1.5,0) {\textbf{Browser}\\ React application\\ {\tiny\code{/verify?proof=}} checks ML-DSA-65\\ against the pinned key};
  \node[box=pqblue,text width=25mm] (cdn) at (6.0,1.25) {\textbf{Cloudflare}\\ static site and\\ {\tiny\code{.well-known}} key file};
  \node[box=pqblue,text width=25mm] (render) at (6.0,-1.25) {\textbf{Render}\\ chemistry back end};
  \node[box=pqblue,text width=38mm] (edge) at (10.9,0) {\textbf{Supabase edge functions}\\ {\tiny\code{submit-quantum-proof}, \code{sync-quantum-proofs}}\\ {\tiny\code{share-certificate}, \code{security-scan}}\\ {\tiny\code{encrypt-api-key}, \code{pqc-signing-key}}};
  \node[box=pqblue,text width=22mm] (ibm) at (16.0,0.8) {\textbf{IBM Quantum}\\ IAM, job records};
  \node[box=pqblue,text width=22mm] (resend) at (16.0,-0.8) {\textbf{Resend}\\ certificate e-mail};
  \node[box=symgreen,text width=38mm] (db) at (10.9,-2.5) {\textbf{Postgres + Vault}\\ API-key ciphertext (AES-256-GCM, v2)\\ master key and ML-DSA seed\\ (service role only); signed proofs};
  \node[box=warnred,text width=22mm] (target) at (16.0,-2.6) {\textbf{Scanned site}\\ any host a user scans};
  \draw[pq] (browser.north east) -- node[lab,sloped,above]{HTTPS} (cdn.west);
  \draw[pq] (browser.east) -- node[lab,above]{HTTPS} (edge.west);
  \draw[pq] (browser.south east) -- node[lab,sloped,below]{HTTPS} (render.west);
  \draw[un] (edge) -- node[lab,right]{internal} (db);
  \draw[ob] (edge.east) -- (ibm.west);
  \draw[ob] (edge.east) -- (resend.west);
  \draw[cl] (edge.south east) -- node[lab,sloped,above]{probes} (target.north west);
  \node[anchor=north west,font=\sffamily\tiny,align=left] at (-0.1,-3.45)
    {\textcolor{pqblue}{\rule[1pt]{10pt}{1.2pt}}\, server selects X25519MLKEM768, measured from outside (Table~\ref{tab:live})\qquad
     \textcolor{warnred}{\rule[1pt]{10pt}{1.2pt}}\, servers select the hybrid; the open-source edge runtime's \code{fetch} offered only X25519 (Methods)\\[1pt]
     \textcolor{classic!90!black}{\rule[1pt]{2pt}{0.8pt}\,\rule[1pt]{2pt}{0.8pt}\,\rule[1pt]{2pt}{0.8pt}\,\rule[1pt]{2pt}{0.8pt}}\, inside a provider, not measurable from outside\qquad
     \textcolor{symgreen!60}{\rule{6pt}{6pt}}\, symmetric protection at rest\qquad
     \textcolor{classic!90!black}{\rule[1pt]{3pt}{0.6pt}\,\rule[1pt]{3pt}{0.6pt}\,\rule[1pt]{3pt}{0.6pt}}\, scanner probe: one opening message, then close};
\end{tikzpicture}
\caption{\textbf{Architecture of the platform and where each post-quantum mechanism applies.} The public front end of every service the browser contacts selects the TLS~1.3 hybrid X25519MLKEM768, as measured by the platform's own probe. The edge functions' outbound calls to IBM Quantum and Resend reach servers that also select the hybrid, but there the client is the edge runtime: its open-source build offered only X25519, and the hosted build has not been measured. Links inside a provider (edge functions to the database, a content-delivery network to the application server behind it) cannot be observed from outside. Stored API keys are protected by AES-256-GCM under a 256-bit master key held in Vault. Quantum-hardware results are signed with ML-DSA-65 by the edge functions that record them and verified in the browser against a public key pinned in the application bundle and published at a well-known URL.}
\label{fig:arch}
\end{figure*}

Figure~\ref{fig:arch} shows the platform. A single-page web application is served through Cloudflare. Server logic runs in Supabase edge functions (Deno isolates) next to a Postgres database whose secrets are held in Supabase Vault. A separate application server on Render runs chemistry workloads, Resend delivers e-mail, and IBM Quantum executes circuits. The web scanner runs inside an edge function and opens raw TCP connections to the host it scans.

We consider an adversary who can record all network traffic today and will own a cryptographically relevant quantum computer at an unknown later date, and who may also obtain database rows (through a backup, a mis-scoped policy or an insider), but not the Vault secrets, which are readable only by the service role. The assets are: confidentiality of data in transit; confidentiality of stored third-party API keys; and integrity of the certificates that vouch for quantum-hardware results, which users share with third parties. TLS certificates remain classical public-key objects. The database provider's session tokens are HMAC-SHA-256, a symmetric mechanism: the argument that Shor's algorithm breaks RSA and elliptic-curve keys gives no corresponding break, and a quantum search is at best quadratically faster than a classical one against the signing secret, whose generation and length we did not audit. No browser yet accepts post-quantum X.509 certificates; Chrome plans to use Merkle Tree Certificates instead and has been testing them with Cloudflare since February 2026 (ref.~\citenum{chromemtc}). Authentication cannot be harvested now and forged later. We return to this gap in the Discussion.

\begin{table*}[t]
\caption{\textbf{Inventory of cryptographic assets, who controls each, and what we observed.} The last column gives the strongest evidence we hold, graded as \emph{deployed} (the code and configuration are in place and were checked there), \emph{controlled test} (we ran the operation and watched it), \emph{production transaction} (we observed it happen on live traffic) or \emph{none}, followed by what remains unknown. No row claims a property we did not observe.}
\label{tab:inventory}
\footnotesize\sffamily
\begin{tabularx}{\textwidth}{@{}p{26mm}XXp{21mm}X@{}}
\toprule
\textbf{Asset} & \textbf{Before (October 2026)} & \textbf{After (from 3--5 November 2026)} & \textbf{Controlled by} & \textbf{Evidence, and what is still unknown} \\
\midrule
Data in transit, client to service (site, database and functions, application server, e-mail API, IBM Quantum) & TLS 1.3; key exchange chosen by each vendor, not measured & Every front end selects X25519MLKEM768 when a client offers it & the vendors, and whichever client connects & \emph{Controlled test}: 18 capability probes and 12 completed handshakes, 4--6 Dec.\ 2026, and for the website third-party scans, 21 and 24 Dec.\ 2026 (Table~\ref{tab:live}). Unknown: what each visitor's browser offers \\
Data in transit, edge functions to IBM Quantum and Resend & Not measured & Servers select the hybrid; the open-source edge runtime's \code{fetch} offered only X25519 & the runtime vendor & \emph{Controlled test} of the open-source build only. Unknown: the hosted runtime, which is the one in production \\
Data in transit inside providers (functions to database; CDN to origin) & Not measured & Not measurable from outside & the providers & \emph{None}. Unknown in both directions \\
Stored third-party API keys & ``v1'': AES-256-GCM, key from PBKDF2 over the first 32 characters of the service-role JWT (a public constant) & ``v2'': AES-256-GCM, 256-bit random master key in Vault, per-user HKDF-SHA-256 subkey, user id as associated data & the platform & \emph{Deployed}, with functional checks; no v1 row remained on 3 Nov.\ 2026. AES-256 keeps a 128-bit margin against Grover\cite{grover1996}. Unknown: whether owners rotated the tokens we asked them to, and what survives in backups \\
Keys issued to users of the platform's API & 256-bit random keys stored as SHA-256 digests; a defect made the endpoints refuse every key & Same format and storage; keys looked up by prefix and compared in constant time & the platform, and whoever holds the key & \emph{Deployed}; a missing key and a well-formed unknown one were refused on 24 Dec.\ 2026. The digest and the stored prefix leave a search over $2^{228}$ keys. Unknown: how holders store their keys \\
Quantum-proof certificates & Base64 JSON in the link, displayed as ``VERIFIED''; proof rows writable by their owners & ML-DSA-65 signature over server-read facts, context \code{sqll/quantum-proof/v1}, pinned key; rows written only by edge functions & the platform & \emph{Deployed} and exercised with synthetic records; \emph{no production transaction} observed to 21 Dec.\ 2026. Unknown: which evidence the signed digest commits to (Table~\ref{tab:digest}) \\
Certificate e-mail & Unauthenticated endpoint e-mailing attacker-chosen, unescaped content & Owner check, signature verified, e-mail built from signed facts with every value escaped & the platform, and the e-mail provider & \emph{Deployed}, with functional checks. The signature covers the proof facts restated in the message, not the delivery, the surrounding wording or a sender's note \\
Web-scanner checks & ``Non-PQ TLS cipher suites'', ``RSA-2048'', ``ECC'' always reported not applicable & Probes of TLS key exchange, certificate keys and SSH key exchange & the platform & \emph{Controlled test} against servers we configured (Table~\ref{tab:groundtruth}). Unknown: how the negative verdict behaves on servers unlike those \\
TLS certificates & ECDSA P-256 and RSA-2048 certificates & Still classical, and no post-quantum option exists; the website's ECDSA key is P-384 since a reissue on 19 Dec.\ 2026 & the certificate authorities and vendors & \emph{Controlled test}: observed on all six endpoints. The RSA-2048 keys are deprecated after 2030\cite{nistir8547}; browsers accept no post-quantum X.509 certificate \\
Database session tokens & HMAC-signed JSON Web Tokens (HS256) & Unchanged & the database provider & \emph{Deployed}. HS256 is symmetric: Shor's algorithm does not apply, and Grover at best halves the exponent of a key search, so the 256-bit tag and the secret's length govern. Unknown: we did not audit how that secret is generated or stored \\
\bottomrule
\end{tabularx}
\end{table*}

\section{Two vulnerabilities found during the migration}

An inventory is the first step of any migration, and ours found two flaws that had nothing to do with quantum computers but would have defeated any post-quantum algorithm placed on top of them. Both were in the platform's own code and have been fixed; we describe them because both patterns are easy to repeat.

\paragraph{A storage key derived from public data} Third-party API tokens (for bug-bounty and ticketing services) were encrypted with AES-256-GCM under a key derived by PBKDF2 from the first 32 characters of the database service-role key, with the user identifier as salt. The service-role key is a JSON Web Token, and the first 32 characters of every such token are the Base64 encoding of its header, \code{\{"alg":"HS256","typ":"JWT"\}}, which is the same in every project. Anyone who obtained an encrypted row and its user identifier could therefore decrypt it. Our functional checks reproduce this: a v1 ciphertext decrypts with nothing but the public prefix and the user identifier (Methods). Strong algorithms did not help, because the secret was not secret. The general lesson is to never derive keys from token prefixes, or from any value whose structure is fixed by a format.

The replacement (``v2'') generates a 256-bit master key inside the database, stores it in Vault where only the service role can read it, derives a per-user subkey with HKDF-SHA-256\cite{rfc5869} using the user identifier as context, and binds the user identifier again as AES-GCM associated data\cite{sp80038d}, so a ciphertext copied onto another user's row fails to decrypt instead of yielding that user's token. AES-256 keeps about 128-bit security against Grover's algorithm\cite{grover1996}, so no post-quantum replacement of the cipher is needed. Three outcomes should be kept apart here, because they mean different things. Every live row was re-encrypted and none in the v1 format remained on 3 November 2026: that is an observed database state. Because the old ciphertext had been effectively readable and may survive in backups, integration owners were asked to rotate their tokens: that is an operational response, not a repair. Whether any owner did rotate is not known to us, and it is the only one of the three that would end the exposure of copies made earlier. Two related functions were deleted: one migration helper with no authentication at all, and one that returned plaintext tokens to their owners and that nothing called.

\paragraph{Forgeable certificates for quantum-hardware results} Users can attach a ``quantum proof'' to a scanner finding: a circuit run on IBM Quantum hardware whose job record and result hash are stored with the finding. The verification page accepted \code{/verify?cert=<base64 JSON>} and displayed whatever the link contained under a green ``VERIFIED'' banner. Anyone could mint one. Worse, the database allowed owners to insert and update their own proof rows, so even a server-side signature would have signed facts the owner had edited. A related endpoint e-mailed a certificate, from the platform's address and without a login check, containing whatever finding details the request supplied, unescaped.

The fix has three parts. Proof rows are now written only by the edge functions that record results. Each proof is signed with ML-DSA-65 at the moment the server records it, over facts the server reads itself (next section). The e-mail endpoint now accepts only a proof identifier, a recipient and a note. It checks that the caller owns the proof and that its signature verifies, then builds the message from the signed facts with every value HTML-escaped. Old \code{?cert=} links now show ``UNVERIFIED LINK''.

\section{Post-quantum signatures on quantum-hardware results}

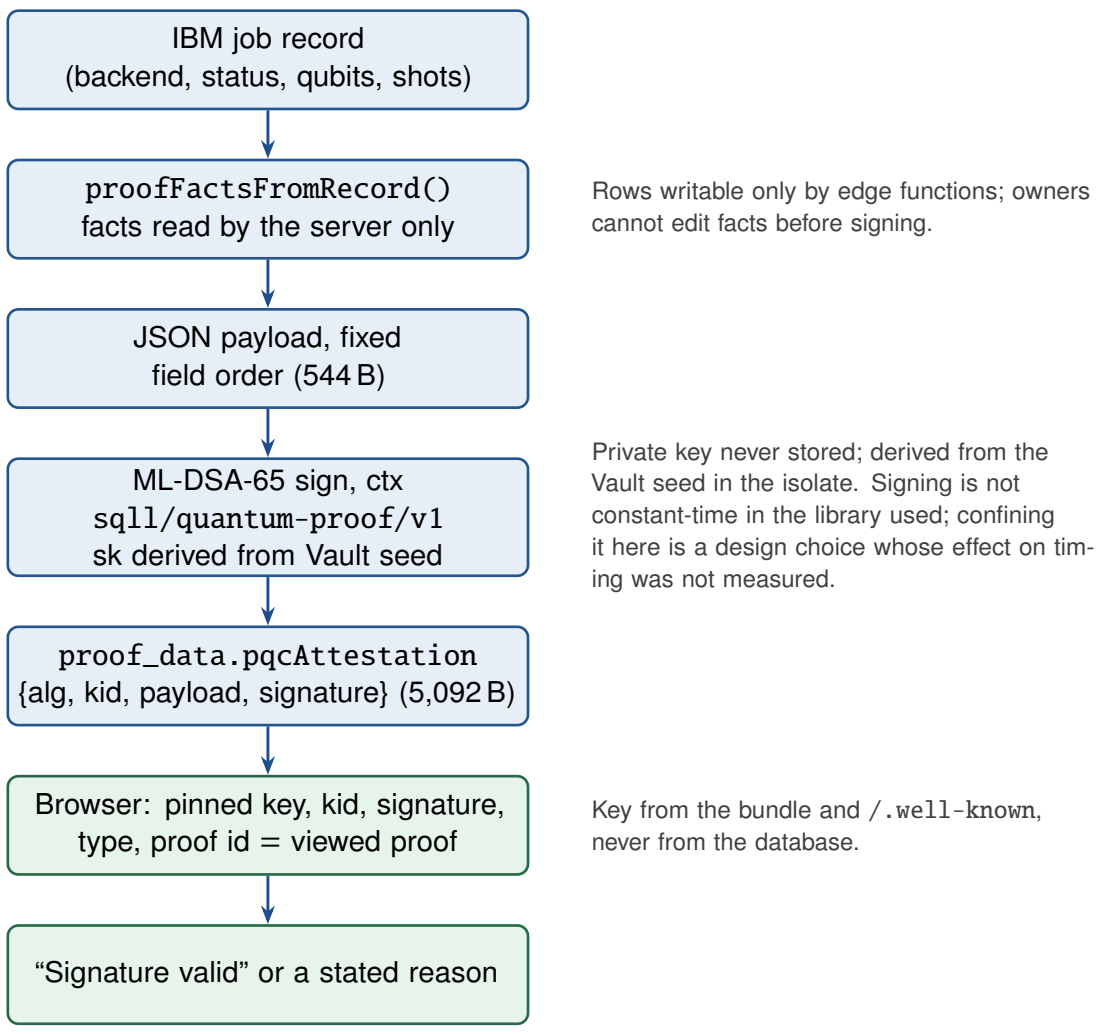
\begin{figure}[t]
\centering
\begin{tikzpicture}[font=\sffamily\scriptsize,
  st/.style={draw=pqblue!80!black,fill=pqlight,rounded corners=2pt,align=center,text width=33mm,minimum height=6.5mm,inner sep=2pt,line width=0.5pt},
  vt/.style={st,draw=symgreen!80!black,fill=symlight},
  arr/.style={-{Stealth[length=3.5pt]},line width=0.55pt,draw=natblue},
  note/.style={font=\sffamily\tiny,align=left,text width=33mm,text=black!75},
  node distance=3.2mm]
  \node[st] (ibm) {IBM job record\\ (backend, status, qubits, shots)};
  \node[st,below=of ibm] (facts) {\code{proofFactsFromRecord()}\\ facts read by the server only};
  \node[st,below=of facts] (payload) {JSON payload, fixed field order (544\B)};
  \node[st,below=of payload] (sign) {ML-DSA-65 sign, ctx \code{sqll/quantum-proof/v1}\\ sk derived from Vault seed};
  \node[st,below=of sign] (store) {\code{proof\_data.pqcAttestation}\\ \{alg, kid, payload, signature\} (5,092\B)};
  \node[vt,below=of store] (verify) {Browser: pinned key, kid, signature,\\ type, proof id $=$ viewed proof};
  \node[vt,below=of verify] (out) {``Signature valid'' or a stated reason};
  \foreach \a/\b in {ibm/facts,facts/payload,payload/sign,sign/store,store/verify,verify/out} \draw[arr] (\a) -- (\b);
  \node[note,right=3mm of facts] {Rows writable only by edge functions; owners cannot edit facts before signing.};
  \node[note,right=3mm of sign] {Private key never stored; derived from the Vault seed in the isolate. Signing is not constant-time in the library used; confining it here is a design choice whose effect on timing was not measured.};
  \node[note,right=3mm of verify] {Key from the bundle and \code{/.well-known}, never from the database.};
\end{tikzpicture}
\caption{\textbf{Signing and verifying a quantum-hardware result.} The server signs facts it has read from its own records and from IBM, never from the request. The verifier trusts only keys pinned outside the database and binds the signature to the proof identifier being viewed. Byte counts are measured (Fig.~\ref{fig:data}b).}
\label{fig:attest}
\end{figure}

Figure~\ref{fig:attest} shows the attestation pipeline. Two edge functions complete proofs: the one that submits the job, if its poll sees the job finish, and a synchronisation function that later reads IBM's own job record. This second path is how most hardware proofs actually complete. Both build the signed facts with the same function, \code{proofFactsFromRecord()}, so the two paths cannot diverge. The facts are the proof and scan identifiers; the finding's stored identifier, title, severity and CVSS score; the IBM job identifier, backend, qubit count and shot count; the job outcome; the verification hash; and the completion time. The backend is taken from IBM's record, not from the request. The payload is serialised with a fixed field order (544 bytes for a typical proof), so the signed bytes never depend on how a caller assembled the object. This is not a canonical JSON scheme such as RFC~8785, and it need not be: the verifier is given the exact signed bytes and never re-serialises them.

The private key is never stored: it is derived inside the isolate from a 32-byte seed held in Vault, so the seed is the long-term secret, and anyone who could read it could sign. Signatures use the FIPS~204 context string \code{sqll/quantum-proof/v1}, so a signature made by the same key for any other purpose never verifies as a proof attestation. The public key (1,952 bytes, key identifier \code{161a3a2a112aca39}, the first 8 bytes of its SHA-256) is pinned in the web application bundle and published at \code{/.well-known/sqll-pqc-keys.json}. Verifiers therefore never take the key from the database, and a database change cannot substitute one. Both copies are served by the platform itself, so an attacker who controlled the website could replace them together. As an independent, dated record, the full SHA-256 fingerprint of the public key is \code{161a3a2a112aca39\allowbreak 112902d468c5c649\allowbreak df530acc83894602\allowbreak 50cb7a2629bc6485}. A new key would receive a new key identifier and be added to the pinned set, so that older proofs still verify. Compromise is the harder case, and the present design answers it too bluntly: removing a key from the pinned set also makes every proof it ever signed unverifiable. That conflates two questions which should be kept apart---whether a signature is valid under the key that made it, and whether that key is trusted now---and a proof signed long before a compromise is not retrospectively false. Separating them needs state the platform does not yet keep: a key history in which each key carries the interval during which it was trusted, each transition signed by the key it replaces, and a fingerprint published somewhere the platform does not control, so that a reader can tell a rotation from a substitution. We have not built this. Until it exists, the accurate statement is narrower: verification shows that a key in today's pinned set signed these bytes. Put as a promise to a relying party, we offer current verification and not historical verification. A reader can learn that a key we trust today signed a proof; a reader cannot learn from us that the key was trusted at the moment it signed, because we keep no signed record of when each key entered or left the set, and the \code{signedAt} time inside the payload is asserted by the same server. Verification checks the algorithm, that the key is pinned, that the key identifier matches, the signature itself, the document type, and that the signed proof identifier equals the proof being viewed. The last check prevents a genuine signature for one proof from vouching for another.

What a valid signature means must be stated precisely: \emph{the platform's server recorded this proof with these values}. The verifier checks the server's claim, not the quantum computation: it cannot see IBM's job record, which only the account holder can read. A signature does not certify that the finding is a real vulnerability. Any FIPS~204 implementation can check an attestation, because the message is the UTF-8 payload and the context string is public; we confirmed this with two (Table~\ref{tab:interface} and Methods).

One field inside that payload is weaker than the rest, and we state the defect rather than describe it away. The \code{verificationHash} is a SHA-256 digest computed by whichever server path records the proof, and the four paths do not digest the same evidence (Table~\ref{tab:digest}). Two of them commit to the submitted circuit and not to the result; one commits to a prefix of IBM's serialised result and not to the circuit; one commits to neither. The signed \code{outcome} field separates \code{simulator} and \code{unconfirmed} (polling stopped before IBM reported the job done; this path had previously been labelled ``completed''), but it does \emph{not} separate the two paths that both record \code{completed}---the submitting function's own poll, which recomputes the digest over the result, and the synchronisation function, which signs the digest written at submission. Since the synchronisation path is how most hardware proofs complete, the common case is a signature over a digest of the circuit. The consequence is the question a careful verifier is left with: a valid signature does not say, for this particular job, which evidence the hash commits to. Everything else in the payload is unambiguous; this field is not, and the fix is to carry the digest's input set in the signed bytes. That change is now written---the payload names the inputs of its circuit digest and carries a separate digest of the result in full, and no completion path overwrites the submission digest---and it was deployed on 19 December 2026. But no proof has been signed under it, and the measurements of the attestation reported here, together with the modules archived with this paper, use the earlier payload. We therefore still do not claim the hash binds the result.

\paragraph{Status in production} Migrations, edge functions and the pinned key were deployed on 2--5 November 2026. The deployed functions were compared file by file with the repository by SHA-256, and the key identifier was checked to be identical in the database, the signing function's response, the bundle, the well-known file and the live site. The 92 proofs recorded before 3 November 2026 are unsigned by design. The proof feature had been hidden since 26 October and was re-enabled on 3 November. At the last check (21 December 2026) no new proof had been generated since, so no signed proof has yet been observed in production. The observation windows differ across this paper: our transport measurements are from 4--6 December 2026, and the third-party check of the website and the signing observation are from 21 December. The end-to-end path has been exercised with synthetic records through the production code (Methods), not with a live hardware job.

What this establishes should be read strictly. Deploying the signing path and exercising it on records of the shape production writes is an implementation result. It is not a demonstration that a circuit run on hardware yielded a proof that was signed, published and then checked by someone else. Closing that gap takes one run and its record: execute a circuit on IBM Quantum; keep the job identifier and backend; let the server build and sign the payload; publish the proof; verify the signature with an independent FIPS~204 implementation rather than the browser code released here; and show that an altered payload is rejected. We treat that demonstration as the first item of further work, not as a result of this paper.

\paragraph{What an outsider can check} The platform documents its public interface on one page\cite{sqllapi}, and Table~\ref{tab:interface} sets out what each part lets a reader verify without trusting our web page. Only one of the statements the platform issues can be checked offline: the signed proof. Its documentation gives the message, the context string, the key location and a short program, and we ran that program as published. On an attestation built by the production module and signed with a throwaway key, it accepted the genuine signature and rejected five altered cases; OpenSSL, which shares no code with the library we sign with, gave the same six verdicts and read the platform's published key as a valid ML-DSA-65 key (Methods). This shows that the format can be checked by a second implementation. It does not replace the live demonstration called for below, since no proof issued by the platform was involved.

Using the interface as a stranger would showed two things. First, publishing a key does not make it reachable. When we first asked for the copy at \code{/.well-known} on 24 December 2026, a site-wide setting of the content-delivery network against attacks was on, and our plain HTTP client received a browser challenge (status 403) there and on every page we requested. The key endpoint, on a different host, kept answering. The setting was turned off the same day; the file then answered with status 200, and the file, the endpoint and the copy archived with this paper held the same key. Whenever that setting is on again, a script will lose the file unless its path is exempted, which is a reason to publish a verification key in more than one place. Second, a web-scanner verification code is a different kind of evidence from a signed proof. It is a random 128-bit identifier, and looking it up returns the platform's current database record, unsigned. It says that the platform vouches for the scan at the moment of asking; it cannot be checked offline and would not reveal a later change to the record.

\begin{table}[t]
\caption{\textbf{The platform's public verification interface and what each part is evidence of.} As documented\cite{sqllapi} and checked on 24 December 2026. None of these needs an account.}
\label{tab:interface}
\scriptsize\sffamily
\begin{tabularx}{\columnwidth}{@{}L{21mm}XX@{}}
\toprule
\textbf{Interface} & \textbf{Returns} & \textbf{What a reader learns} \\
\midrule
\code{/verify} and its proof download & Payload, ML-DSA-65 signature, key identifier & Checkable offline: a holder of the signing key signed exactly these bytes \\
\code{GET /pqc-signing-key} & Current public key and its identifier & Which key the server signs with now; answered, and matched the archived copy \\
\code{/.well-known/\allowbreak sqll-pqc-keys.json} & Every published key, the context string, the message format & All that offline checking needs; matched the archived copy once a site-wide browser challenge was turned off \\
\code{GET /web-scanner-verify} & Scan target, date, check and finding counts, or a badge & The platform's present, unsigned statement; an unknown code is refused with status 404 \\
\bottomrule
\end{tabularx}
\end{table}

\section{Measuring post-quantum readiness remotely}

\begin{figure}[t]
\centering
\begin{tikzpicture}[font=\sffamily\tiny,
  lane/.style={draw=classic,line width=0.4pt},
  msg/.style={-{Stealth[length=3pt]},line width=0.55pt},
  hd/.style={font=\sffamily\scriptsize\bfseries,text=natblue,anchor=west},
  v/.style={anchor=north west,align=left,text width=80mm,inner sep=0pt}]
  \foreach \y/\t in {0/{a\enspace TLS 1.3 key exchange (port 443)}, -2.2/{b\enspace Certificate keys over TLS 1.2 (port 443)}, -4.4/{c\enspace SSH key exchange (port 22)}} {
    \node[hd] at (0,\y) {\t};
    \node[anchor=south] at (0.5,\y-0.5) {probe};
    \node[anchor=south] at (7.9,\y-0.5) {server};
    \draw[lane] (0.5,\y-0.5) -- (0.5,\y-1.4);
    \draw[lane] (7.9,\y-0.5) -- (7.9,\y-1.4);
  }
  \draw[msg,draw=pqblue] (0.5,-0.75) -- node[above]{ClientHello offering only the ML-KEM hybrid groups, X25519MLKEM768 share (1,216\B)} (7.9,-0.75);
  \draw[msg] (7.9,-1.2) -- node[above]{ServerHello, HelloRetryRequest or alert; probe closes} (0.5,-1.2);
  \node[v] at (0.1,-1.5) {\textcolor{symgreen}{\textbf{hybrid selected}} (0x11EC, 0x11EB, 0x11ED) or \textcolor{symgreen}{\textbf{requested in retry}}\enspace \textcolor{warnred}{\textbf{offer rejected}}: alert 40, 70 or 71\enspace otherwise inconclusive};
  \draw[msg] (0.5,-2.95) -- node[above]{ClientHello with ECDSA-only (119\B) or RSA-only (125\B) cipher suites} (7.9,-2.95);
  \draw[msg] (7.9,-3.4) -- node[above]{ServerHello and Certificate, in the clear; probe closes} (0.5,-3.4);
  \node[v] at (0.1,-3.7) {key type, size and earliest expiry\enspace \textcolor{warnred}{\textbf{RSA $\le$ 2048 bits}}: finding\enspace ECC: readiness note};
  \draw[msg] (0.5,-5.15) -- node[above]{identification string only} (7.9,-5.15);
  \draw[msg] (7.9,-5.6) -- node[above]{identification line and KEXINIT, in the clear; probe closes} (0.5,-5.6);
  \node[v] at (0.1,-5.9) {\textcolor{symgreen}{\textbf{advertised}}: ML-KEM or sntrup761 hybrid in KEXINIT\enspace \textcolor{warnred}{\textbf{not advertised}}: absent from KEXINIT\enspace no reply on port 22};
\end{tikzpicture}
\caption{\textbf{The three readiness probes.} Each sends one opening message, reads the server's first reply and closes; no key is agreed and nothing is authenticated. Message sizes are those of the production probe for a host name of 11 characters.}
\label{fig:probes}
\end{figure}
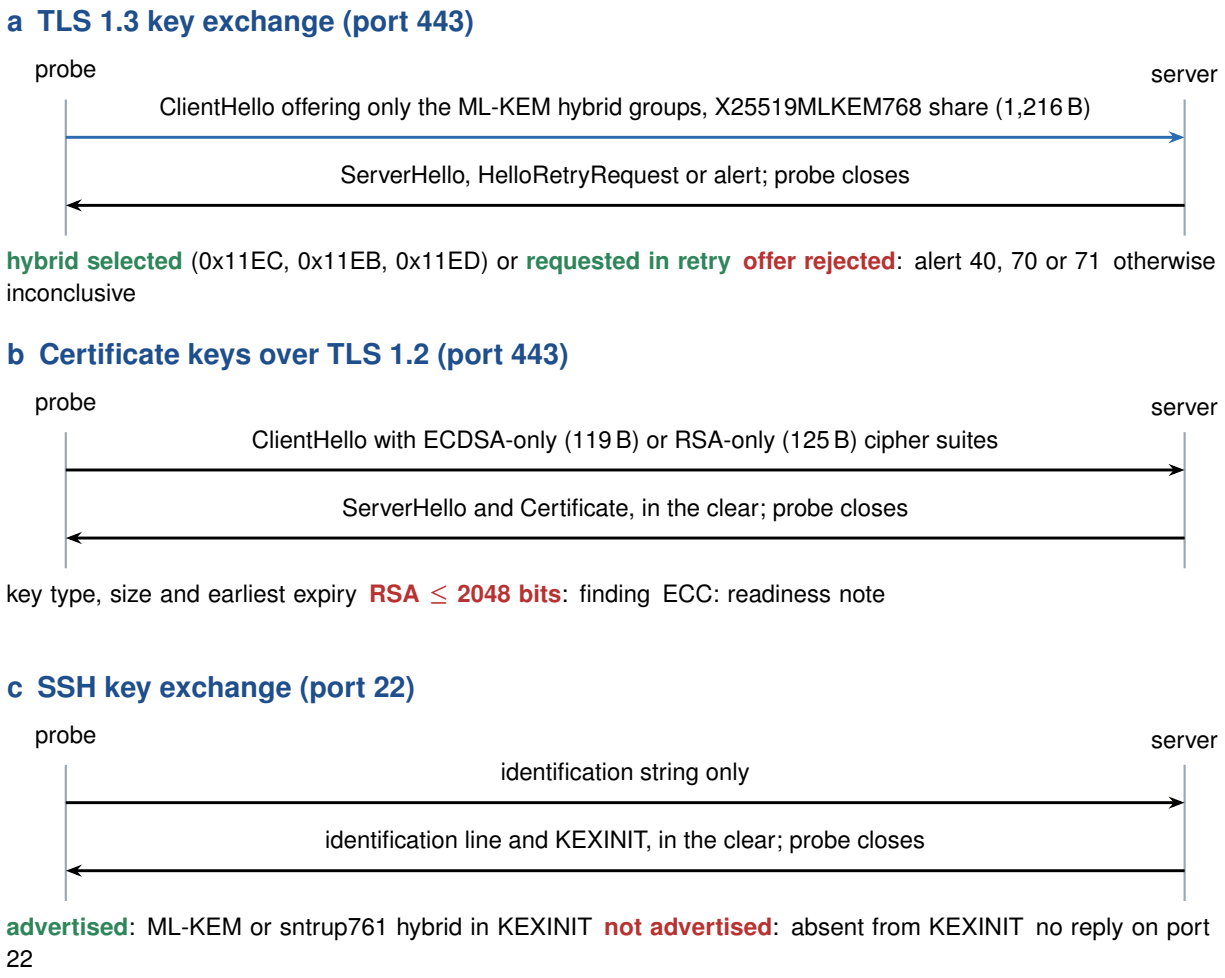

A browser never reports which key exchange a server chose, and \code{fetch()} cannot be asked. The scanner therefore speaks just enough of each protocol to read the server's choice from its first reply and then closes the connection. No handshake is completed and nothing is decrypted or authenticated (Fig.~\ref{fig:probes}).

\paragraph{Two different questions} Readiness can be measured in two senses, which should not be mixed. \emph{Capability}: will a server accept a post-quantum key exchange, and which group does it select among those offered? \emph{Negotiated connection}: which group did a complete, authenticated connection actually use? The probes described here answer the first and nothing more. They stop at the server's first reply, so they show what a server selects for one ClientHello, not that a full handshake with the same client would succeed, nor what any particular user's browser ends up using. For the platform's own dependencies we therefore also report completed handshakes, made with a reference client rather than the probe. The two are kept apart in Table~\ref{tab:live}, and a capability result is never offered as evidence about a live connection.

\paragraph{TLS key exchange} The probe sends one TLS~1.3 ClientHello\cite{rfc8446} that offers \emph{only} the three standardised ML-KEM hybrid groups (X25519MLKEM768, SecP256r1MLKEM768 and SecP384r1MLKEM1024)\cite{rfc10024}, with a genuine 1,216-byte X25519MLKEM768 key share (a 1,184-byte ML-KEM-768 encapsulation key followed by a 32-byte X25519 public key). What the probe can report is the wire observation, and we now name the verdicts after it rather than after an inference. A ServerHello selecting a hybrid group establishes that the server selected that group for this offer. A HelloRetryRequest naming one establishes that the server asked for that group; it is weaker, because no authenticated handshake followed. An alert establishes that this offer was rejected, and the alert says why in the protocol's terms: \code{handshake\_failure} means the peers found no acceptable parameters, \code{protocol\_version} concerns the version offered, and neither enumerates the server's groups. Anything else is reported as inconclusive rather than guessed. The module shipped here still labels the rejected case \code{classical\_only}, which claims more than the evidence; renaming it is listed in Further work, and the results files record the alert alongside the label so a reader can apply the narrower reading.

\paragraph{Certificate keys} In TLS~1.3 the certificate is encrypted, so the probe sends two TLS~1.2 ClientHellos, one offering only ECDSA cipher suites and one only RSA suites, because many servers hold one certificate of each kind. It reads the key type and size from the cleartext Certificate message. What this establishes is narrower than ``the server's certificate'': it is the certificate the server chose to present for these particular TLS~1.2 offers, and a server that negotiates only TLS~1.3 encrypts its certificate, so for such a service the probe yields no certificate observation at all. An RSA key of 2,048 bits or less is reported as a finding: NIST deprecates it after 2030\cite{nistir8547}. An ECC key is reported as a readiness note, because browsers accept no post-quantum X.509 certificate yet\cite{chromemtc} and certificates cannot be harvested for later forgery.

\paragraph{SSH key exchange} The probe connects to port~22, sends only an identification string, reads the server's identification line and its \code{SSH\_MSG\_KEXINIT}, which is sent in the clear\cite{rfc4253}, and closes. KEXINIT establishes what the peer advertised, which is what an OpenSSH~10.1 client reads before it warns\cite{openssh101}: the server advertises post-quantum key exchange if its list contains \code{mlkem768x25519-sha256}, \code{mlkem768nistp256-sha256}, \code{mlkem1024nistp384-sha384} or \code{sntrup761x25519-sha512} (with or without the \code{@openssh.com} suffix)\cite{rfc10042,rfc9941,openssh10}. A refusal or a timeout on port~22 establishes only what was reachable from this vantage point; it is not evidence that the host runs no SSH service, which may be on another port, behind a filter, or reachable only from elsewhere.

\paragraph{Validation} Each probe was compared with a reference implementation (Table~\ref{tab:validation}); the logged comparison is in the archive. On 16 large public sites, the TLS probe's verdict matched OpenSSL~3.5.9 \code{s\_client} offering the same three groups: 11 sites selected X25519MLKEM768, 4 rejected the hybrid-only offer, and 1 did not answer either client. Agreement of this kind has a limit worth stating: two clients can receive the same rejection without either of them learning why, so the four negatives are evidence that the probe reads the wire correctly, not evidence about those servers' group inventories. On the 15 sites that answered, the certificate keys read by the probe matched those OpenSSL read with ECDSA-only and RSA-only cipher suites, including servers that hold only one certificate and an RSA-4096 key. On three public SSH servers, the key-exchange list read by the probe was identical to the ``peer server KEXINIT proposal'' printed by OpenSSH~10.6 with \code{-vv}. In an earlier, unarchived check the probe read seven public SSH servers, all of which offered ML-KEM. The classical-only SSH verdict has been exercised only against local fixture servers. These run an SSH server that offers ML-KEM on the clean fixture sites. On a deliberately weak one it offers only classical key exchange. Nine automated test files (90 tests) cover the probes, the attestation format, pinned keys, the key-storage formats and the certificate e-mail, and all pass in the platform's repository. Five of them (59 tests) need only the archived modules and pass from the archive with \code{npm test}.

\paragraph{Servers whose configuration we set} Comparing two clients cannot show that a shared verdict is right, because neither knows what the server supports. We therefore ran the production probe against seven local listeners whose configuration we chose in advance, three times each (6 December 2026, \code{results/ground-truth.json}; \code{openssl s\_server} 3.5.9 with a self-signed certificate, and two plain TCP listeners). Every verdict was stable across the three repeats, and inconclusive outcomes are counted, not discarded (Table~\ref{tab:groundtruth}). Both positive verdicts were correct, including the retry case: a server offering only SecP256r1MLKEM768 answered the probe's X25519MLKEM768 key share with a HelloRetryRequest, and the probe named the right group. All three listeners that are not TLS servers were called inconclusive. The failure is the one the vocabulary above predicts. A listener offering no post-quantum group and a TLS~1.2-only listener---built from the same OpenSSL, which does implement X25519MLKEM768---both drew the \code{classical\_only} label, the first on a \code{handshake\_failure} alert and the second on a \code{protocol\_version} alert. Only the first is right. For the second the correct answer is that the server's groups are unknown, because it never offered TLS~1.3. So the probe's positive verdicts are sound on these configurations, its inconclusive verdicts are honest, and its negative verdict conflates ``offers no hybrid'' with ``would not speak TLS~1.3 to us''. Seven listeners we built ourselves are a small and friendly sample; the value of the exercise is that the one disagreement is a defect in the verdict's meaning rather than in its parsing, which no amount of agreement with another client would have exposed.

\begin{table}[t]
\caption{\textbf{Validation of the probes against reference implementations.} Run on 4 December 2026 unless stated; per-site results are in \code{results/validation.json}.}
\label{tab:validation}
\footnotesize\sffamily
\begin{tabularx}{\columnwidth}{@{}L{13mm}>{\raggedright\arraybackslash}XL{24mm}@{}}
\toprule
\textbf{Probe} & \textbf{Compared with} & \textbf{Result} \\
\midrule
TLS 1.3 & OpenSSL 3.5.9 \code{s\_client}, 16 public sites & identical verdicts: 11 hybrid selected, 4 offer rejected, 1 no reply \\
Certificates & OpenSSL 3.5.9, the same 16 sites & identical key types and sizes on all 15 that replied \\
SSH & OpenSSH 10.6p1 \code{ssh -vv}, 3 public servers & identical KEXINIT lists \\
SSH & 7 public servers (3 Dec.; not archived) & all offered ML-KEM \\
All & 90 tests in 9 files (repository); 59 in 5 files (archive) & all passed \\
\bottomrule
\end{tabularx}
\end{table}

\begin{table}[t]
\caption{\textbf{The TLS probe against listeners whose configuration we set} (6 December 2026, three probes each, every verdict stable across the three; \code{results/ground-truth.json}). The last column asks whether the verdict is no stronger than the reply supports. By category: 2 of 2 positive verdicts, 1 of 2 rejections and 3 of 3 inconclusive outcomes.}
\label{tab:groundtruth}
\scriptsize\sffamily
\begin{tabularx}{\columnwidth}{@{}XL{20mm}L{11mm}@{}}
\toprule
\textbf{What the listener really offers} & \textbf{Probe verdict} & \textbf{Warranted} \\
\midrule
TLS 1.3, X25519MLKEM768 first & hybrid selected in ServerHello & yes \\
TLS 1.3, only SecP256r1MLKEM768 & hybrid requested in retry & yes \\
TLS 1.3, classical groups only & offer rejected, \code{handshake\_failure} & yes \\
TLS 1.2 only, from a build that does implement X25519MLKEM768 & offer rejected, \code{protocol\_version} & \textcolor{warnred}{no}: the groups are unknown \\
TCP, accepts and closes & inconclusive & yes \\
TCP, answers with a text line & inconclusive & yes \\
Nothing listening & inconclusive & yes \\
\bottomrule
\end{tabularx}
\end{table}

\paragraph{The platform's own dependencies} On 4 December 2026 we ran the production probe code against the platform's website and the five services it depends on (Table~\ref{tab:live}). Every endpoint selected X25519MLKEM768 in all three probes (18 of 18). Because this probe offers only the hybrid groups, it shows that each endpoint supports the hybrid; the group a given connection uses also depends on the client. We therefore also offered both X25519MLKEM768 and X25519, with a key share for each, as browsers do. With the hybrid listed first, all six endpoints selected it. With X25519 listed first, five still selected the hybrid; IBM Cloud's token service followed the client's order and selected X25519, in both runs that included this test. A client that prefers the hybrid, as current browsers and Node.js do, therefore gets it from every dependency.

These are capability results. To see what a complete connection uses, we opened one full TLS~1.3 connection to each endpoint with OpenSSL~3.5.9 in each of the two client orders, read the group the connection used and closed it without sending a request (6 December 2026, \code{results/negotiated-tls.json}). All twelve handshakes completed with the certificate chain verified, and 11 of the 12 used X25519MLKEM768; the exception was again IBM Cloud's token service with X25519 listed first. The two measurements agree, including on the exception, which is the useful part of the result: for these endpoints a one-message probe predicted what a full handshake does. That cannot be assumed in general, which is why both are reported. Every endpoint also presented both an ECDSA P-256 and an RSA-2048 certificate, depending on the cipher suites offered. The website's certificates were reissued on 19 December 2026, after these runs, and its ECDSA key is now P-384; it is still classical. The identical certificate pairs suggest that we mostly measured the providers' content-delivery front ends rather than the servers behind them. Under NIST's schedule the RSA certificates are the first item that must change; it is the certificate authorities and vendors, not the platform, who will change them. The probe to port~22 of the website, which is served through a content-delivery network, timed out on a filtered port; that establishes only that nothing answered us there. In the last run, a TLS key-exchange probe took a median of 29\ms to reach its verdict (range 17--182\ms) and a certificate probe 24\ms (range 14--173\ms), including DNS resolution and connection setup.

\paragraph{A third-party check of the website} The measurements above were all made by us. For the one endpoint that carries the platform's name we therefore also asked for an assessment by a scanner we neither wrote nor ran, the Qualys SSL Labs server test\cite{ssllabs} (21 December 2026, \code{results/ssl-labs.json}). It tested the four addresses at which the content-delivery network serves the site, two IPv4 and two IPv6, with identical results. Each accepts TLS~1.2 and TLS~1.3 only, prefers X25519MLKEM768 to the four elliptic-curve groups it also supports, and was graded A+, the highest grade; a test on 19 December had given the same grade\cite{sqllssl}. This agrees with our probe and our completed handshakes. The scanner also simulates connections from 68 client versions, of which 52 connected, 14 of them over TLS~1.3. The four recent browsers in that set (Chrome~131, Edge~131, Firefox~135 and Opera~117) used X25519MLKEM768, and the ten older clients used a classical group. The same server thus gives a post-quantum connection or a classical one depending on who connects, which is the distinction between capability and negotiated connection drawn above.

On 24 December 2026 the site's settings at the content-delivery network were changed three times, and we measured it after each change. The first turned off TLS~1.2 and also set the lifetime in the HTTP Strict Transport Security (HSTS) header, which asks browsers to insist on HTTPS, from one year to zero; the second restored the year; the third turned TLS~1.2 back on. Post-quantum key exchange was unaffected throughout: each time, three of three capability probes and both completed handshakes, in either client order, used X25519MLKEM768 (\code{results/website-recheck.json}), and SSL Labs, with identical results on all four addresses, found it preferred and used by the same four simulated browsers. The grade moved all the same, from A+ to A$-$, then to A, then back to A+. The step from A$-$ to A followed the HSTS lifetime and the step from A to A+ followed TLS~1.2, although SSL Labs does not state its reasons. While TLS~1.2 was off, 14 of the 68 simulated clients connected instead of 52. With it on, a client limited to TLS~1.2 gets in but negotiates X25519, because the hybrid exists only in TLS~1.3. The stricter protocol setting thus had the lower grade, and no grade reflected the post-quantum property.

The grade needs reading with the same care as our own verdicts. It rates the TLS configuration of a public front end, which here is largely the content-delivery network's work, and it is not a measure of post-quantum security: the certificates behind an A+ are ECDSA and RSA. It says nothing about the platform's other five endpoints, its outbound connections, its key storage or its signatures.

Two kinds of link cannot be seen from outside: those inside a provider, such as edge functions to the database and the content-delivery network to an application server behind it, and those on which the platform is the client. For the second kind the client is the edge runtime. Its outbound \code{fetch}, which the edge functions use to reach IBM Quantum and Resend, negotiated X25519 with a test server that prefers X25519MLKEM768 in the open-source Supabase Edge Runtime~1.77.9, whereas Node.js~26 negotiated the hybrid with the same server (Methods). The runtime's source repository builds its TLS library with a cryptographic provider that implements no post-quantum group\cite{edgeruntime}. The hosted runtime has not yet been measured. If it behaves the same, the requests that carry the platform's IBM and Resend credentials are not protected against later decryption.

\begin{table}[t]
\caption{\textbf{Capability probes and completed handshakes for the platform's own endpoints.} \emph{Capability} (4 December 2026, one ClientHello each, no handshake completed): \emph{hybrids only}, three probes offering only the ML-KEM hybrids, all of which selected X25519MLKEM768 (``hybrid''); \emph{both offered}, one probe offering X25519MLKEM768 and X25519 with key shares for both, in the two client orders. \emph{Full handshake} (6 December 2026, OpenSSL 3.5.9, certificate chain verified, no request sent): the group the completed connection used, in the same two orders. Paired cells read hybrid-first, then X25519-first. Verdicts were identical across runs. Certificate keys are those of 4 December; the website's ECDSA key has been P-384 since 19 December. The database host is anonymised.}
\label{tab:live}
\footnotesize\sffamily
\begin{tabularx}{\columnwidth}{@{}>{\raggedright\arraybackslash}XL{8.5mm}L{13mm}L{13mm}L{14mm}@{}}
\toprule
\textbf{Endpoint (role)} & \textbf{Hybrids only} & \textbf{Both offered} & \textbf{Full handshake} & \textbf{Certificate keys} \\
\midrule
Website (Cloudflare) & hybrid & hybrid, hybrid & hybrid, hybrid & P-256, RSA-2048 \\
\code{<project>.supabase.co} (database, functions) & hybrid & hybrid, hybrid & hybrid, hybrid & P-256, RSA-2048 \\
Render application server & hybrid & hybrid, hybrid & hybrid, hybrid & P-256, RSA-2048 \\
Resend e-mail API & hybrid & hybrid, hybrid & hybrid, hybrid & P-256, RSA-2048 \\
IBM Quantum API & hybrid & hybrid, hybrid & hybrid, hybrid & P-256, RSA-2048 \\
IBM Cloud IAM & hybrid & hybrid, X25519 & hybrid, X25519 & P-256, RSA-2048 \\
\midrule
\multicolumn{5}{@{}l@{}}{Website, SSL Labs (21 Dec.): X25519MLKEM768 preferred, A+, on 4 of 4 addresses} \\
\multicolumn{5}{@{}l@{}}{Website, SSL Labs (24 Dec., final settings): same preference, A+, on 4 of 4 addresses} \\
\multicolumn{5}{@{}l@{}}{Website, port 22: no reply (filtered); SSH support unknown} \\
\multicolumn{5}{@{}l@{}}{Outbound \code{fetch}, open-source Edge Runtime 1.77.9: X25519} \\
\bottomrule
\end{tabularx}
\end{table}

\section{Cost of the migration}

\begin{figure*}[t]
\centering
\includegraphics[width=\textwidth]{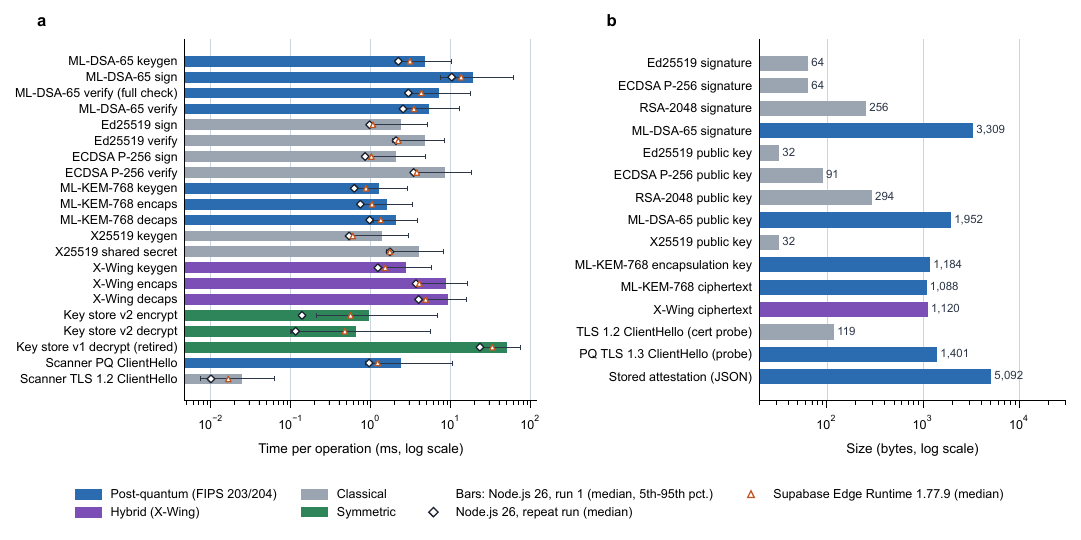}
\caption{\textbf{Cost of the post-quantum operations.} \textbf{a}, Time per operation, measured through the production modules. Bars are medians of the first Node.js run over 200 interleaved rounds and whiskers its 5th--95th percentiles; open markers are the medians of the repeat Node.js run and of the Supabase Edge Runtime run. ML-DSA-65 verification cost 1.1--1.6 times Ed25519 verification and less than ECDSA P-256 verification in the same pure-JavaScript library family; ML-DSA-65 signing cost 8--13 times Ed25519 signing but happens once per result. The retired key-storage format (PBKDF2, 100,000 iterations) was 69--210 times slower to decrypt than the replacement and offered no security, because its password was public. \textbf{b}, Sizes of keys, signatures, ciphertexts and protocol messages. An ML-DSA-65 signature is 52 times larger than an Ed25519 signature, and the probe's post-quantum ClientHello (1,401\B) is 11--12 times larger than its TLS~1.2 ClientHellos (119 and 125\B).}
\label{fig:data}
\end{figure*}

Figure~\ref{fig:data} and Table~\ref{tab:bench} report the cost of every post-quantum operation the platform performs, measured through the production modules with the same library version the edge functions import (\code{@noble/post-quantum} 0.7.1, pure JavaScript). The classical baselines use \code{@noble/curves} 2.4.0, also pure JavaScript, so the comparison is like for like. The harness ran three times on 4 December 2026 on one laptop: twice under Node.js~26 on Windows, the first time under heavy load with the processor observed at 1.1\,GHz, and once in the Supabase Edge Runtime~1.77.9, the Deno-based runtime of the platform's edge functions, in a Linux container (Methods). Absolute times of the JavaScript operations differed by a factor of 1.8--2.6 between runs, and those of the short WebCrypto key-storage operations by up to 6.8. The ratios between post-quantum and classical operations also changed, by up to a factor of 1.6, so we report them as ranges over the three runs. These runs size the operations for this platform; with one processor model, one library version and three runs they cannot support a general performance claim about the algorithms or the libraries, and we make none.

\paragraph{Signatures} Signing an attestation with ML-DSA-65 took a median of 10.3--18.9\ms in the three runs, against 1.0--2.4\ms for Ed25519 and 0.9--2.1\ms for ECDSA P-256, or 8.0--12.7 times Ed25519. Within a run the spread was wide (5th--95th percentile 7.5--60.4\ms in the first run) because ML-DSA signing uses rejection sampling and so needs a variable number of iterations. Verification, which every visitor to a certificate page performs, took 2.5--5.4\ms for the signature alone and 3.0--7.2\ms for the full check including key identification. Where that verification actually happens is a visitor's browser, and none of these numbers were taken in one: the runs are Node.js and a local edge-runtime container on a single laptop, so they bound what the same library costs on that machine and say nothing about the distribution across browsers, devices or hosted isolates. In every run that was slower than Ed25519 verification (by 13--57\%) and faster than ECDSA P-256 verification. Since signing happens once per proof on the server and verification happens on every view, the cost falls where it is cheapest. The price is size. The signature is 3,309 bytes and the stored attestation object 5,092 bytes, 52 times an Ed25519 signature.

\paragraph{Key exchange} ML-KEM-768 key generation, encapsulation and decapsulation took 0.6--1.3, 0.7--1.6 and 1.0--2.1\ms, faster in every run than an X25519 shared-secret computation in the same library family (1.7--4.0\ms). Building the scanner's post-quantum ClientHello, including generating fresh ML-KEM-768 and X25519 key pairs, took 1.0--2.4\ms, small beside the network round trip of a probe.

\paragraph{Key storage} Encrypting or decrypting a stored token with the v2 format, including the HKDF derivation, took 0.1--0.9 and 0.1--0.6\ms. The retired v1 format took 23--50\ms to decrypt because of its 100,000 PBKDF2 iterations. Its cost bought no security, because its password was public.

\begin{table}[t]
\caption{\textbf{Median cost of each operation} (ms; 200 interleaved rounds per run) and the range, over the three runs, of its ratio to the classical operation it replaces or accompanies. N1, N2: first and repeat Node.js~26 runs; ER: Supabase Edge Runtime~1.77.9.}
\label{tab:bench}
\footnotesize\sffamily
\begin{tabularx}{\columnwidth}{@{}Xrrrl@{}}
\toprule
\textbf{Operation} & \textbf{N1} & \textbf{N2} & \textbf{ER} & \textbf{Ratio (range)} \\
\midrule
ML-DSA-65 sign & 18.92 & 10.30 & 13.48 & 8.0--12.7$\times$ Ed25519 \\
ML-DSA-65 verify (signature) & 5.40 & 2.53 & 3.45 & 1.13--1.57$\times$ Ed25519 \\
ML-DSA-65 verify (full check) & 7.16 & 2.96 & 4.28 & 0.85--1.14$\times$ P-256 \\
ML-DSA-65 key generation & 4.73 & 2.21 & 3.09 & --- \\
ML-KEM-768 encapsulate & 1.58 & 0.74 & 1.04 & 0.39--0.60$\times$ X25519 \\
ML-KEM-768 decapsulate & 2.10 & 0.97 & 1.34 & 0.52--0.77$\times$ X25519 \\
PQ ClientHello & 2.39 & 0.95 & 1.22 & --- \\
Key storage v2 decrypt & 0.65 & 0.11 & 0.48 & 0.005--0.014$\times$ v1 \\
\bottomrule
\end{tabularx}
\end{table}

\section{Discussion}

\paragraph{What the migration achieved and what it did not} For a platform of this kind, confidentiality against a future quantum adversary turned out to depend almost entirely on vendors, at both ends of each connection. On the server side they already provide it: every dependency selects an ML-KEM hybrid when a client offers one, and Internet-scale studies find the same concentration of support in a few large providers\cite{wickramasinghe2026,dubey2026}. On the client side, the platform's outbound connections are made by its edge runtime, and the open-source build we tested offers no post-quantum group. Whether those links are protected therefore depends on the runtime vendor, and the platform must check the hosted runtime rather than assume it. The platform's own contribution was to measure this rather than assume it, to remove two flaws in its own cryptography, and to add post-quantum integrity where it issues statements others rely on. Public-key authentication remains classical everywhere: certificates are ECDSA and RSA. The session tokens are a different matter and should not be counted with them, since HMAC is symmetric. This is the expected state in 2026. Browsers do not accept post-quantum X.509 certificates, Chrome's planned route being Merkle Tree Certificates\cite{chromemtc}, and forging a signature requires the quantum computer at the time of the attack. Under NIST's schedule\cite{nistir8547}, however, the RSA-2048 certificates every dependency still presents will be deprecated after 2030.

\paragraph{Lessons} Three points generalise. First, audit before migrating: both serious flaws we found would have survived any change of algorithm. Second, sign only what the server has read itself, bind the signature to the object it describes, and pin the verification key outside the database it protects. Without these, a post-quantum signature merely vouches for attacker-chosen data. Third, measure the vendors' choices instead of trusting them, from both ends. A one-message probe shows what a server supports and prefers, and one request to an endpoint that reports the negotiated group shows what one's own runtime offers.

\paragraph{Choosing not to add primitives} We considered a general-purpose hybrid KEM, X-Wing\cite{barbosa2024,xwingdraft}, and the Matrix messaging protocols. The platform has nothing that encrypts to a recipient's public key: transport uses the vendors' hybrids, storage is symmetric, and proofs are signed, not encrypted. Adding either would introduce a primitive with nothing to protect. X-Wing is the planned choice if the platform ever encrypts to a recipient, for example to deliver encrypted reports. The library already in use implements it, and we measured it alongside the deployed operations: encapsulation took 3.7--8.8\ms in the three runs, 2.1--2.3 times an X25519 shared-secret computation. Because X-Wing is outside the deployed design, that figure is kept here and in the archived data rather than in Table~\ref{tab:bench}.

\paragraph{Limitations} \emph{Signing authority.} The private key is never stored, but the seed it is derived from is the long-term secret, and the seed is readable by any holder of the database service-role credential. That credential, not the signing function, is the real boundary of the signing authority. There is no rotation procedure, no audit record of signing beyond the proof row each signature is attached to, and the table of published keys can be edited by the same credential (Methods).

\emph{Side channels.} The ML-DSA implementation used is self-audited and its signing is not constant-time. Confining it to an isolated edge function is our stated reason for not running it anywhere else; whether that confinement impedes an attacker's timing we did not measure, and we therefore claim no mitigation. No side-channel assessment has been carried out.

\emph{Cost measurements.} These are exploratory and single-machine: three runs on one laptop with one processor model, two in Node.js and one in the edge runtime, with one library version, and not on the hosted edge runtime or on a range of client devices. Absolute times differed by a factor of about two between runs and the post-quantum to classical ratios by up to 1.6, so the numbers here size the operations for this platform and should not be read as a general benchmark of the algorithms or the libraries. A generalisable one would need several hardware classes, repeated sessions on each, and dispersion reported as median, interquartile range, 95th percentile, standard deviation and a confidence interval; the harness now records those statistics, but we report only what we measured.

\emph{Measurement coverage.} The ``18 of 18'' result is three probes of each of six endpoints, not eighteen independent endpoints, and the completed handshakes are two connections to each of the same six. The probes see the providers' front ends; links inside providers cannot be observed, and the hosted edge runtime's outbound client has not been measured. The third-party scan covers the website alone, and its four addresses are one provider's front end, not four independent servers. The SSH probe covers only port~22 of the scanned host name. For a server that accepts only TLS~1.3, certificate keys cannot be read without completing a handshake. For part of 24 December the platform's own website was such a server: our certificate probe returned no key for it, and said why, while completed handshakes showed one P-384 and one RSA-2048 certificate. With TLS~1.2 on again the probe read both keys.

\emph{What a probe verdict means.} The verdicts are reported here as wire observations, but the shipped module still names its negative verdict \code{classical\_only}, and the known-configuration run shows that this name covers two different situations: a server that offers no hybrid, and a listener that never offered TLS~1.3 at all (Table~\ref{tab:groundtruth}). Seven listeners of our own are also a narrow basis. A HelloRetryRequest naming a hybrid is weaker evidence than a completed handshake, and the certificate probe speaks only for the certificate a server presents to a TLS~1.2 offer.

\emph{Remaining gaps in our own cryptography.} The key-storage associated data binds a ciphertext to its user but not to its row, so a ciphertext moved between two integrations of the same user still decrypts. Closing it means deriving the subkey and setting the associated data over the user identifier, the table and row identifier and a format version together, and testing relocation, replay and cross-record substitution; we have not done this. In the payload studied here the signed \code{verificationHash} does not say which evidence it digests, and on the path that completes most hardware proofs it digests the circuit rather than the result (Table~\ref{tab:digest}). Web-scanner verification codes are looked up, not signed. The API keys we issue are bearer secrets: hashing protects the stored copy, but the key itself crosses the network with every request, so its confidentiality against later decryption rests on the key exchange the caller's own client negotiated. Public-key trust is not independent of the platform, a compromised key cannot yet be distinguished from a rotated one, and we promise current verification only. No signed proof has been observed from a live hardware job.

Most importantly, this is a case study of one platform. The readiness of the wider web, which the probes are designed to measure, is the subject of a planned study whose protocol we give in Methods.

\paragraph{Further work} Eight items follow from those gaps, in the order we intend to close them. The first three are the ones that would turn this paper's most distinctive assertions into evidence a reader can inspect. First, the live demonstration described above: one hardware job carried through signing, publication and verification by an independent FIPS~204 implementation (a step so far exercised only on a synthetic attestation), with a negative test on an altered payload, published as a portable example---signed bytes, context string, public key and expected outcome---in an archive with a stable identifier. Second, one controlled request from the hosted edge function itself to an endpoint that reports the negotiated group, recording the runtime version, region and date; that characterises one client-endpoint pair, and extending it to IBM and Resend needs destination-specific evidence. Third, exercising the payload that names the digest's input set and digests the result in full under a pinned field order---deployed on 19 December, after the attestation measurements reported here, and not yet carried by any signed proof---and renaming the probe's negative verdict after the wire observation, with a wider set of known-configuration servers behind it. Then: a key history that separates each key's validity interval from its present trust status, with transitions signed by the key they replace and a fingerprint published outside the platform's control; binding stored-credential ciphertext to its row and format version, with relocation, replay and substitution tests; a side-channel assessment of the signing path, or a constant-time implementation to run it with; and cost measurements that reach the places the cost is paid---the full verification path in a desktop browser and in a lower-powered mobile device, and cold against warm signing in the hosted runtime---on several hardware classes with dispersion reported. An independent review of the cryptography, which this work has not had, would cut across all eight.

\paragraph{Related work} Hybrid post-quantum key exchange was explored in TLS by the Open Quantum Safe project\cite{stebila2016} and benchmarked in TLS\cite{paquin2020,sikeridis2020}. Its security as a combiner was analysed in ref.~\citenum{bindel2019}. Signal's PQXDH added ML-KEM to an end-to-end messaging handshake and was formally verified\cite{pqxdh,bhargavan2024}. Several 2026 studies have measured post-quantum TLS across the Internet. Wickramasinghe et al.\ followed about one million domains from 11 vantage points between July 2025 and March 2026 and found that Cloudflare and Fastly account for nearly 70\% of the post-quantum TLS adoption they observed\cite{wickramasinghe2026}. Dubey and Varshney found hybrid post-quantum key exchange on about 49\% of 32,011 domains and no hybrid post-quantum certificates\cite{dubey2026}. Haque et al.\ found X25519MLKEM768 in 2.6\% of successful connections across seven TLS-based services\cite{haque2026}, and Loizou and Ghadafi found post-quantum key exchange on 1,788 of 4,063 HTTPS services of UK organisations\cite{loizou2026}. Cloudflare reports that the share of origin servers supporting post-quantum key exchange towards its network grew from 0.5\% in 2023 to 12.8\% in 2026 (ref.~\citenum{cloudflareorigins}). Our results for one small platform agree: every dependency inherits its key exchange from its provider. What we add is the operator's view (which links a small platform controls, which it inherits, and how to check each) together with a probe that reads TLS key exchange, certificate keys and SSH key exchange in one opening message each. Such measurements rely on Internet-wide scanning practice\cite{zmap}. Signed statements about computations are the basis of Certificate Transparency\cite{rfc6962}, in-toto\cite{intoto} and Sigstore\cite{sigstore}; our attestations apply the same idea to results from quantum hardware, with a post-quantum signature.

One distinction deserves emphasis, because the words are close. Verifying a quantum computation is a research problem of its own: interactive protocols let a classical client check a quantum prover's work under cryptographic assumptions\cite{mahadev2018}, among the approaches surveyed in ref.~\citenum{gheorghiu2019}. Our attestations do nothing of that kind. They are remote attestation in the systems sense\cite{coker2011}---a signed statement by one party about what it observed, of the family used by trusted-execution environments\cite{costan2016} and by software supply-chain tooling\cite{intoto,sigstore}---and here the attesting party is the platform's own server, while the quantum hardware signs nothing and holds no key. A reader who wants evidence about the computation itself needs the first line of work, not this one. What our scheme removes is a weaker failure: before it, the certificate was whatever the link contained.

\section{Methods}

\subsection{Code under test}
All measurements call five production modules copied unchanged from the platform's repository at commit \code{566c978f}: the attestation format, key storage, and the TLS, certificate and SSH probes. The archive also holds two further modules for reading and testing, the certificate e-mail builder and the browser verifier; SHA-256 digests of all seven are in \code{src/MANIFEST.txt}. The modules are pure TypeScript with injected I/O, which is why the same code runs in the Deno edge runtime, in the browser, in the unit tests and in our Node.js harness.

What a reader can check from the archive alone should be stated exactly. The digests in \code{src/MANIFEST.txt} let anyone confirm that the modules the harnesses measure are the files shipped here, and \code{npm test} re-runs the functional checks against them. The correspondence between those files, the platform's repository at commit \code{566c978f} and the functions running in production is not independently checkable: the repository is not public, and the file-by-file comparison with the deployed functions reported above was made by us. Publishing those seven modules at that commit, or granting a reviewer access to it, is what would close the gap; we note it as an open item rather than claim third-party verifiability.

\subsection{Key storage}
Format v2 is \code{v2:<iv>:<ciphertext>}. The 96-bit IV is random, and the AES-256-GCM key comes from HKDF-SHA-256 with salt \code{sqll/api-key/v2}, the Vault master key as input keying material and the user identifier as \code{info}. The user identifier is also the GCM associated data. Format v1, kept read-only for migration, used PBKDF2-SHA-256 with 100,000 iterations over the 32-character token prefix, salted with the user identifier, and no associated data. Format detection matches the v1 shape exactly, so a plaintext token containing a colon is still treated as plaintext and encrypted.

\subsection{Attestation format}
The attestation is \code{\{alg:"ML-DSA-65", kid, payload, signature\}}, where \code{payload} is the exact signed UTF-8 JSON (version, type, issuer, the facts listed in the main text, and \code{signedAt}, in a fixed field order), \code{signature} is the Base64 FIPS~204 signature with the context string, and \code{kid} is the first 8 bytes of SHA-256 of the public key in hexadecimal. We checked nine properties with the production code (all passed). A genuine attestation verifies. Each of the following is rejected: a payload altered after signing (severity changed); a signature with one Base64 character changed; a genuine signature presented for another proof identifier; verification under an unpinned key; and a signature made without the context string. A v2 ciphertext decrypts for its owner and fails for another user identifier. A v1 ciphertext decrypts using only the public JWT prefix and the user identifier, which reproduces the vulnerability.

\subsection{What the verification hash commits to}
Four server paths record a proof, and each computes the \code{verificationHash} differently (Table~\ref{tab:digest}). All four digest a UTF-8 string of \code{|}-separated fields with SHA-256 and store the result in hexadecimal. The submitting function writes a digest over the submission when it inserts the row. Its own poll, if the isolate survives long enough to see IBM report the job done, computes a second digest and writes that one instead. The synchronisation function never recomputes: it signs whichever digest is already on the row, which for a hardware job is the submission digest.

Three details matter for anyone checking a digest. Missing information is represented as the two-character string \code{\{\}}: the circuit is serialised as \code{JSON.stringify(circuit ?? \{\})} and IBM's result as \code{JSON.stringify(data ?? \{\})}, so a job submitted without a circuit, and a completion whose result fetch failed, digest the same bytes as an empty object and are not distinguishable from one that genuinely held nothing. The result is truncated to its first 2,048 characters. That bound exists to cap the work done inside the isolate for an arbitrarily large result object; it has no scientific justification, and we do not claim the digest covers the result. Field order in both serialisations is the order of the parsed JSON, which comes from the provider's response rather than from a canonical form, so a digest over a result is reproducible only from the same bytes IBM returned.

The honest summary is that the digest ties a proof to inputs held by whoever already has them, and that a third party can recompute none of the four without the circuit or IBM's result. Making it mean one thing needs the digest's input set named inside the signed payload, and the result digested in full under a pinned field order. Both were deployed on 19 December 2026, after the attestation measurements reported here, so this table describes the earlier payload, which is the one those measurements used and the one in the archive.

\begin{table}[t]
\caption{\textbf{What the signed \code{verificationHash} digests, by completion path.} Fields are joined with \code{|} and hashed with SHA-256. \code{circuit} and \code{result} are serialised with \code{JSON.stringify}, with \code{\{\}} where the value is absent. The two paths that record \code{completed} digest disjoint evidence, and the signed payload does not record which path produced it.}
\label{tab:digest}
\scriptsize\sffamily
\begin{tabularx}{\columnwidth}{@{}L{14mm}XL{13.5mm}@{}}
\toprule
\textbf{Path} & \textbf{Digest input, in order} & \textbf{Signed outcome} \\
\midrule
Submission, simulator & job id, finding id, qubits, backend, circuit & \code{simulator} \\
Submit poll, job done & job id, finding id, qubits, \code{completed}, completion time, first 2,048 characters of the result & \code{completed} \\
Submit poll, gave up & job id, finding id, qubits, \code{timeout}, completion time & \code{unconfirmed} \\
Synchronisation, job done & unchanged from submission: job id, finding id, qubits, backend, circuit & \code{completed} \\
\bottomrule
\end{tabularx}
\end{table}

\subsection{Offline verification by a second implementation}
The script \code{probe/offline-verify.mjs} builds an attestation with the archived production module from synthetic facts, signs it with a key generated for that run and discarded, and checks it twice: with the program printed in the platform's documentation, which uses \code{@noble/post-quantum}~0.7.1, and with \code{openssl pkeyutl} (OpenSSL~4.1.0), passing the context string through the \code{context-string} option. Six cases were run on 24 December 2026: the genuine attestation; an altered severity; one flipped bit in the signature; another public key; the context string omitted; and a different context string. Both implementations accepted the first and rejected the other five. Repeating the run with the platform's current module, whose payload names its digest inputs, gave the same verdicts; that module is not in the archive. The script also confirms that the published key is 1,952 bytes, that its identifier is the first 8 bytes of its SHA-256, and that OpenSSL parses it. With \code{--live} it requests the two published copies of the key by plain HTTP GET and makes no attempt to pass a challenge. Both live runs are archived: the one in which the key file was challenged and the one after the setting was turned off. They were made from one network.

\subsection{Signing authority and key lifecycle}
The seed is 32 bytes drawn by the database's own random generator in migration \code{20261102100000}, and is created only if no secret of that name exists; there is no rotation step. It is read through a \code{security definer} SQL function whose execute privilege is revoked from \code{public}, \code{anon} and \code{authenticated} and granted to the service role. The signing module derives the ML-DSA-65 key pair from it inside the isolate and caches the derivation for that isolate's lifetime, so the private key exists only in memory and is never written; a failed read is not cached, so one transient failure does not disable signing for the life of the isolate. Signing itself keeps no state between calls. The first signature, or a request to the public key endpoint, records the public half in \code{pqc\_signing\_keys}, a table that anyone may read and that only the service role may write; the endpoint needs no login because it returns a public value and writes only what the server derives from its own seed. If signing fails the proof is still saved, unsigned, rather than saved with a signature nobody can check.

Three consequences follow, and we state them rather than mitigate them. Anyone holding the service-role credential can read the seed and sign; the boundary of the signing authority is that credential. There is no signing audit log: the only record of a signature is the attestation stored on the proof row it describes, whose \code{signedAt} time lies inside the signed bytes. The key table records a creation time for each key, but it is not itself signed and the same credential can edit it, so it is not an immutable history. Seed backup and recovery are whatever the database provider's backups give; losing the seed leaves existing proofs verifiable from the published public key but allows no new signature under that key identifier.

\subsection{Benchmark protocol}
Each operation was first warmed up. A batch size $k$ was then calibrated so that one batch took about 2\ms ($k=1$ for operations slower than that). In each of 200 rounds every operation ran one batch, in an order rotated by one position per round, and one sample was the batch time divided by $k$. Interleaving spreads slow changes in load over all operations within a run; it does not make ratios independent of load or runtime, as the three runs show. Times are wall-clock (\code{process.hrtime} from \code{node:process}, in both runtimes), and asynchronous WebCrypto operations include their scheduling. Messages were the 544-byte attestation payload (signatures) and a 40-character token (key storage). All three runs used one laptop: Intel Core i5-1145G7 (8 logical cores, 2.6\,GHz nominal), 24\,GiB memory, Windows~11, with the operating system's balanced power plan. Runs 1 and 2 used Node.js~26.13.0. During run~1 the processor was observed at 1.1\,GHz and other workloads (an antivirus scanner, a virtual machine and a development server) were running; run~2 followed about two hours later. Run~3 used the Supabase Edge Runtime~1.77.9 (compatible with Deno~2.1.4, V8~11.6) in a Linux container under Docker Desktop, the runtime image that Supabase's tools use to run edge functions locally, with the same benchmark module and library files; the timer's resolution there was a few microseconds, small beside the 2-ms batches. All runs used \code{@noble/post-quantum} 0.7.1 and \code{@noble/curves} 2.4.0. Sizes were taken from the objects produced, not from specifications, and they agree with FIPS~203 and FIPS~204. The harness also records the quartiles, the interquartile range, the standard deviation and a 95\% interval for the mean, so that runs on different machines can be compared on spread as well as centre; the three runs reported here were made before that addition, so their stored files carry the median, the 5th and 95th percentiles and the mean, and a fresh run records the fuller set.

\subsection{Live probes}
The probe harness adapts Node.js sockets to the probes' connection interface. For each endpoint it ran three TLS key-exchange probes, each with a fresh ML-KEM-768 and X25519 key share; two browser-like probes, harness code rather than production code, each offering X25519MLKEM768 and X25519 with key shares for both, in the two orders; and one certificate probe (two connections). It ran one SSH probe on the website's host only. The timeouts were 8\,s for TLS and 6\,s for SSH. Time to verdict includes DNS resolution and TCP connection setup. The harness was run three times on 4 December 2026, the first time without the browser-like probes; all verdicts agreed. The database host is probed only when its name is supplied in an environment variable, so a reader's run of the harness reports five endpoints, not six. To see which group an outbound \code{fetch} negotiates, we requested Cloudflare's public research endpoint \code{pq.cloudflareresearch.com/cdn-cgi/trace}, which prefers X25519MLKEM768 and reports the group used, once from Node.js~26.13.0 and once from a function running in the Edge Runtime~1.77.9 container.

\subsection{Completed handshakes}
The capability probes do not finish a handshake, so the group a real connection uses was measured separately with a reference client. On 6 December 2026, for each of the six endpoints and each of the two client orders (X25519MLKEM768 then X25519, and the reverse), one connection was opened with \code{openssl s\_client -tls1\_3 -groups}, the group the connection used was read and the connection was closed without sending a request: twelve connections in all. OpenSSL reports the group as \code{Negotiated TLS1.3 group} when it was reached through the hybrid key share or a HelloRetryRequest and as \code{Peer Temp Key} otherwise, so both lines were read and the source is recorded for each row in \code{results/negotiated-tls.json} along with the certificate-verification result. This is a measurement of what a connection uses, not of what a user's browser would choose, which depends on that browser's own group list and order.

\subsection{Third-party assessment}
The website was assessed on 21 December 2026 through the public interface of the SSL Labs server test (engine 2.4.3, rating criteria 2009q), which connects from its own network and uses none of our code. The script \code{probe/ssl-labs.mjs} requests an assessment, waits for it and writes two files: the interface's answer in full (\code{results/ssl-labs-raw.json}) and the fields reported here (\code{results/ssl-labs.json}). The public web page shows whichever assessment is the most recent, so the archived answer, not the page, is the record of this result. The simulated clients are the scanner's models of those versions, not connections from real users. The 19 December grade is taken from the platform's own announcement\cite{sqllssl}; its raw answer was not archived. The certificate reissue date was read from the certificates, in this answer and with OpenSSL. The three assessments of 24 December used the same script and engine version, were each requested as new, and are stored beside the first with their raw answers (\code{ssl-labs-2026-12-24-hsts-off.json}, \code{ssl-labs-2026-12-24-tls13-only.json} and, for the final settings, \code{ssl-labs-2026-12-24.json}). The script \code{probe/website-recheck.mjs} made our own measurements after each change: the archived probe modules, one OpenSSL~4.1.0 connection offering each TLS version from 1.0 to 1.3, two with the hybrid and X25519 in either order, two that accept only one type of certificate, and one HTTP request for the HSTS header.

\subsection{Validation runs}
The validation harness ran each probe and a reference client against the same hosts on 4 December 2026: OpenSSL~3.5.9 \code{s\_client} with TLS~1.3 and the same three hybrid groups; OpenSSL with TLS~1.2 and ECDSA-only or RSA-only cipher suites, reading the leaf certificate with \code{openssl x509}; and OpenSSH~10.6p1 \code{ssh -vv} in batch mode, reading the server's key-exchange list after removing signalling entries such as \code{ext-info-s}, as the probe does. The sites were 16 large public services chosen in advance, without knowing their verdicts. An earlier validation in November 2026, on 10 sites for TLS and 8 for certificates, also gave identical results, but its per-site record was not kept, so we replaced it with this logged run.

\subsection{Known-configuration servers}
The ground-truth harness (\code{probe/ground-truth.mjs}) starts each listener itself, so the correct answer is fixed before the probe runs. It generates a self-signed RSA-2048 certificate with OpenSSL, then for each case starts \code{openssl s\_server 3.5.9} on a loopback port with the groups and protocol versions named in Table~\ref{tab:groundtruth} (\code{-tls1\_3 -groups X25519MLKEM768:X25519}; \code{-tls1\_3 -groups SecP256r1MLKEM768}; \code{-tls1\_3 -groups X25519:P-256}; \code{-tls1\_2}), or a plain Node.js TCP listener that either closes in silence or answers with one line of text, or nothing at all on a closed port. The production probe then runs three times against each, through the same socket adapter the live harness uses, with a 5-s timeout. The TLS~1.2 case matters because the same OpenSSL build implements X25519MLKEM768: the listener's groups are therefore not in question, only the version it offers, which is what makes the probe's negative verdict wrong there rather than merely unlucky. Every verdict, its \code{detail} string and the alert behind it are recorded, and the summary counts cases by verdict category with inconclusive outcomes in the denominator.

\subsection{Ethics}
The probes perform no authentication and no exploitation. Each sends one opening message, reads the reply and closes the connection. The live probes in this paper targeted only the platform's own website and the services it uses. The completed handshakes finished a TLS connection to those same six endpoints, two connections each, and sent no request over it. The third-party assessment, which is more intrusive because it tests for known TLS flaws, was requested only for the platform's own website. The validation runs (Table~\ref{tab:validation}) made single connections to large public services; the SSH comparison attempted no login beyond the default exchange of a client in batch mode. The vulnerabilities reported were in the authors' own system and were fixed before publication.

\subsection{Planned measurement study}
The probes are designed for a measurement of post-quantum readiness across the web, which we have not yet run. The planned protocol is as follows. Draw a sample from a research top-sites list\cite{tranco}. Run the three probes once per host, with a global rate limit and a public opt-out page, following accepted scanning practice\cite{zmap}. Re-check a random subsample with OpenSSL and OpenSSH. Report aggregate shares only: post-quantum TLS, RSA-2048 certificates, and SSH with post-quantum key exchange, broken down by hosting provider where visible. Hosts that offer only classical key exchange will not be named.

\section{Data availability}
All measured data reported here (benchmark results of the three runs summarised as medians and percentiles, object sizes, functional checks, capability-probe and validation verdicts, the known-configuration verdicts, the completed-handshake results, the third-party assessment, the outbound key-exchange check, the offline-verification verdicts and test output) are in the \code{results} directory of the code and data archive released with this paper (on arXiv, its ancillary files). Two kinds should be read differently: the benchmark, size, functional-check and known-configuration files are deterministic offline results that a reader can reproduce, while the probe, validation and handshake files record live measurements of third-party services whose outcome may differ when they are repeated. Which production assertions rest on code that is not public is stated under Code under test.

\section{Code availability}
The benchmark, live-probe and validation harnesses, the figure script, the unit tests that run without the platform's repository, and the production modules they call are in the same archive. After \code{npm install}, \code{npm run all} reruns every measurement except the third-party assessment (\code{node probe/ssl-labs.mjs}), the website recheck (\code{node probe/website-recheck.mjs}) and the offline-verification check (\code{node probe/offline-verify.mjs}) and redraws Fig.~\ref{fig:data}; the edge-runtime steps need Docker and the Supabase Edge Runtime image, the validation, known-configuration, website-recheck and offline-verification steps need OpenSSL~3.5 or later (and OpenSSH for the validation step), and the probes contact the hosts named in Methods. \code{npm run ground-truth} contacts nothing outside the machine it runs on: it starts its own listeners and re-derives Table~\ref{tab:groundtruth}. Not reproducible from the archive are the earlier SSH check of seven servers and the four test files that import the platform's application code; these files are included for reading.

{\footnotesize
\setlength{\bibsep}{1.5pt}
\renewcommand{\refname}{References}

}

\section{Acknowledgements}
The authors thank the maintainers of the open-source \code{noble} cryptography libraries, OpenSSL and OpenSSH, whose implementations served as the reference for the validation. The authors used a generative AI assistant (Claude, Anthropic) to help draft the text and write the measurement harnesses; the authors checked the text, code, data and references and take responsibility for them.

\section{Author contributions}
H.B. conceived the study, designed and implemented the migration and probes, led the measurements, and led the writing of the manuscript. M.H.S. and N.M. assisted with the measurements, contributed to writing the paper, evaluated the work, and formatted the manuscript. M.H. was responsible for project administration. All four authors agreed to be named as authors and to the submission of this manuscript.

\paragraph{CRediT roles} \emph{H.B.}: Conceptualization, Methodology, Software, Investigation (lead), Writing (original draft, lead). \emph{M.H.S.}: Investigation (supporting), Validation, Writing (original draft, supporting), Writing (review and editing). \emph{N.M.}: Investigation (supporting), Validation, Writing (original draft, supporting), Writing (review and editing). \emph{M.H.}: Project administration.

\section{Competing interests}
The authors are affiliated with Sonicium Quantum Lab Ltd., which operates the platform studied. The platform's web scanner, which includes the probes described here, is part of its commercial offering.

\end{document}